\documentclass[11pt]{article}
\usepackage{authblk}
\usepackage[a4paper,margin=1in]{geometry}
\usepackage{amsmath,amssymb,amsthm,mathtools}
\usepackage{bm}
\usepackage{mathrsfs}
\usepackage{enumitem}
\usepackage{hyperref}
\numberwithin{equation}{section}

\newtheorem{theorem}{Theorem}[section]
\newtheorem{proposition}[theorem]{Proposition}
\newtheorem{lemma}[theorem]{Lemma}
\newtheorem{corollary}[theorem]{Corollary}

\theoremstyle{definition}

\theoremstyle{remark}

\usepackage{graphicx}
\usepackage{subcaption}
\newcommand{\R}{\mathbb{R}}
\newcommand{\Z}{\mathbb{Z}}
\newcommand{\A}{\mathcal{A}}
\DeclareMathOperator{\Ai}{Ai}
\title{Logarithm Laws for Discrete-Time Quantum Walks}
\author[1]{Zengjing Chen}
\author[2]{Hao Jiang}
\affil[1]{Shandong National Center for Applied Mathematics, Shandong University, Jinan, 250100, China}
\affil[2]{School of Mathematics, Shandong University, Jinan, 250100, China}
\affil[2]{Emails: \texttt{907960709@qq.com}}
\date{}
\begin{document}
\maketitle
\begin{abstract}
We establish logarithmic laws for one-dimensional discrete-time quantum walks. More precisely, for a sequence of independent terminal-position measurements $X_n$, we prove that
$$\underset{n\to\infty}{\limsup }\ \frac{X_n-|a|n}{n^{\frac13}(\log n)^{\frac23}} = \left ( \frac{|b|\sqrt{|a|}  } {2\sqrt2}  \right ) ^\frac23 ,\qquad  P-a.s.;$$
and
$$\underset{n\to\infty}{\liminf }\ \frac{X_n+|a|n}{n^{\frac13}(\log n)^{\frac23}} =-\left ( \frac{|b|\sqrt{|a|}  } {2\sqrt2}  \right ) ^\frac23  ,\qquad  P-a.s.$$
\end{abstract}
\section{Introduction}
Classical random walks are fundamental models in probability theory, and their long-term behavior has been a central topic of research. The laws of large numbers, central limit theorems, large deviation principles, and laws of the iterated logarithm have been systematically developed for random walks and partial sums of independent random variables. In particular, the law of the iterated logarithm describes the long-term extremal behavior of a random walk in the almost-sure sense and refines the strong law of large numbers and the central limit theorem by identifying the precise scale of the largest fluctuations of its partial sums. Khinchin first established this law for Bernoulli trials \cite{Khintchine1924}
. Kolmogorov subsequently extended it to sequences of independent random variables satisfying suitable conditions on variance growth and increment size \cite{Kolmogoroff1929}
, while Hartman and others established the classical version for independent and identically distributed random variables with finite, positive variance \cite{HartmanWintner1941}
.
For the simple symmetric random walk $S_n$, the classical law of the iterated logarithm states that
$$
\limsup_{n\to\infty}
\frac{S_n}{\sqrt{2n\log\log n}}
=1,
\qquad
\liminf_{n\to\infty}
\frac{S_n}{\sqrt{2n\log\log n}}
=-1,
\qquad
\mathrm{a.s.}.
$$

Quantum walks may be viewed as natural extensions of classical random walks within the framework of quantum mechanics. The concept was introduced in early work by Aharonov et al. \cite{Aharonov1993}
, and its limit theory has since attracted considerable attention \cite{Kempe2003,Konno2008,VenegasAndraca2012}
. For one-dimensional discrete-time quantum walks, Konno established a fundamental weak limit theorem, which serves as a quantum analogue of the classical central limit theorem: the rescaled position $X_n/n$ converges weakly to a compactly supported, non-Gaussian distribution \cite{Konno2002,Konno2005}
. Using Fourier methods and spectral analysis, Grimmett et al.~extended related results to multidimensional quantum walks \cite{Grimmett2004}
. Significant progress has also been made for quantum walks driven by random coins. Konno studied spatially random coins and established corresponding weak limit theorems \cite{Konno2009}
; Joye investigated temporally random coins and obtained diffusive limits and moderate deviation results \cite{Joye2011}
; and Ahlbrecht et al.~considered coins with both spatial and temporal randomness, identifying decoherence effects induced by averaging over the randomness and proving Gaussian central limit theorems under suitable assumptions \cite{Ahlbrecht2012}
. In another direction, Sunada et al.~developed a more refined asymptotic analysis of transition probabilities for one-dimensional discrete-time quantum walks, obtaining oscillatory asymptotics in the allowed region, Airy-type asymptotics near the walls, and large deviation estimates in the hidden region \cite{SunadaTate2012}
.

Although these results provide a fairly comprehensive description of the distributional limits of quantum walks, a natural question remains: do quantum walks admit a logarithmic law analogous to the classical law of the iterated logarithm? Such questions remain insufficiently explored for one-dimensional discrete-time quantum walks. Building on Konno's limit theory and the Sunada--Tate asymptotic results for the wall and hidden regions, this paper investigates logarithmic laws for one-dimensional discrete-time quantum walks.

The paper is organized as follows. Section 2 defines the one-dimensional discrete-time quantum walk and derives an integral representation of its transition amplitudes. Section 3 establishes uniform Airy asymptotics for the position probabilities near the wall. Section 4 gives large deviation estimates in the hidden region near the wall, and Section 5 establishes exponential decay estimates in the hidden region away from the wall. Section 6 proves logarithmic laws for one-dimensional discrete-time quantum walks.
\section{Discrete-Time Quantum Walks}
Consider a discrete-time quantum walk on the one-dimensional integer lattice $\mathbb{Z}$. Unlike a classical random walk, its state comprises both the particle's position and a two-dimensional internal state. The state space is therefore the Hilbert space
\begin{equation}
\mathcal{H}
:=
\ell^2(\mathbb{Z};\mathbb{C}^2)
=
\left\{
f:\mathbb{Z}\to\mathbb{C}^2:
\|f\|_{\mathcal{H}}^2
:=\sum_{x\in\mathbb{Z}}\|f(x)\|_{\mathbb{C} ^2}^2
<+\infty
\right\}.
\end{equation}
For any $f,g\in\mathcal{H}$, define the inner product by
\begin{equation}
\langle f,g\rangle_{\mathcal{H}}
:=\sum_{x\in\mathbb{Z}}\langle f(x),g(x)\rangle_{\mathbb{C} ^2}.
\end{equation}
Here $\|\cdot\|_{\mathbb{C}^2}$ and $\langle\cdot,\cdot\rangle_{\mathbb{C}^2}$ denote the standard norm and inner product on $\mathbb{C}^2$, respectively.

For any $x\in\mathbb{Z}$ and $u\in\mathbb{C}^2$, define $\delta_x\otimes u\in\mathcal{H}$ by
\begin{equation}
(\delta_x\otimes u)(y)
=
\begin{cases}
u, & y=x,\\
0, & y\neq x.
\end{cases}
\end{equation}
Let $e_1,e_2$ be the standard orthonormal basis of $\mathbb{C}^2$. Then
$
\left\{
\delta_x\otimes e_1,
\delta_x\otimes e_2:
x\in\mathbb{Z}
\right\}
$
is an orthonormal basis of $\mathcal{H}$. The vector $\delta_x\otimes e_j$ represents a particle at site $x$ with internal state $e_j$.

We next specify the one-step evolution of the discrete-time quantum walk. Let the coin operator $A\in U(2)$ be written as
\begin{equation}
A=
\begin{pmatrix}
a & b\\
c & d
\end{pmatrix},
\qquad
A^*A=AA^*=I.
\end{equation}
Decompose $A$ by columns as
$
A=P+Q,
$
where
\begin{equation}
P
:=
\begin{pmatrix}
a & 0\\
c & 0
\end{pmatrix},
\qquad
Q
:=
\begin{pmatrix}
0 & b\\
0 & d
\end{pmatrix}.
\end{equation}
Define the unitary operator $U:\mathcal{H}\rightarrow\mathcal{H}$ by
\begin{equation}\label{演化}
(Uf)(x)
:=
P f(x+1)+Q f(x-1),
\qquad
f\in\mathcal{H},
\quad
x\in\mathbb{Z}.
\end{equation}
The operator $U$ describes the one-step evolution of the discrete-time quantum walk. Since the coin matrix $A$ is unitary, the resulting evolution operator $U$ is also unitary, ensuring that the state remains normalized throughout the evolution.

Suppose that the initial position is $x\in\mathbb{Z}$ and the initial internal state is a unit vector $\varphi\in\mathbb{C}^2$, with $\|\varphi\|_{\mathbb{C}^2}=1$. The initial state is then $\delta_x\otimes\varphi$, and after $n$ steps the state is
$U^n(\delta_x\otimes\varphi)$.
Accordingly, the probability of observing the particle at site $y\in\mathbb{Z}$ upon a position measurement at step $n$ is defined by
\begin{equation}
p_n(x,y)
:=
\left\|
U^n(\delta_x\otimes\varphi)(y)
\right\|_{\mathbb{C}^2}^2.
\end{equation}
The unitarity of $U$ and the normalization $\|\varphi\|_{\mathbb{C}^2}=1$ imply that
$\sum_{y\in\mathbb{Z}}p_n(x,y)=1$.
Thus, $\{p_n(x,y)\}_{y\in\mathbb{Z}}$ is a probability distribution on $\mathbb{Z}$.

As in the one-dimensional classical random walk, the discrete-time quantum walk is spatially translation invariant:
\begin{equation}
p_n(x,y)
=
p_n(0,y-x),
\qquad
x,y\in\mathbb{Z}.
\end{equation}
When studying its probability distribution and asymptotic properties, we may therefore take the initial position to be the origin $x=0$ without loss of generality. Write
$p_n(y):=p_n(0,y).$
Since each step changes the position by exactly one unit, for $|y|>n$ we have
$p_n(y)=0$.
Moreover, after $n$ steps the particle can reach only positions of the same parity as $n$. Hence, when $n+y$ is odd,
$p_n(y)=0$; when $n+y$ is even, $y$ is called an accessible lattice site.
\subsection{Konno's Limit Theorem and Asymptotic Regions}
\begin{theorem}[Konno's limit theorem]
Let $X_n$ denote the observed position of a one-dimensional discrete-time quantum walk at step $n$, with initial state $\delta_0\otimes\varphi$, where
$
	\varphi
	:=(\alpha,\beta)^T
	\in \mathbb{C}^2$, 
	$|\alpha|^2+|\beta|^2=1
$, and let the coin operator be
$$
	A
	:=
	\begin{pmatrix}
	a & b\\
	c & d
	\end{pmatrix}
	\in U(2),
	\qquad
	0<|a|<1.
$$
Then there exists a random variable $Z^\varphi$ such that $X_n/n$ converges in distribution to $Z^\varphi$.
The probability density function of $Z^\varphi$ is
$$
	f(x)
	=\frac{\sqrt{1-|a|^2}(1-\lambda x)}
	{\pi(1-x^2)\sqrt{|a|^2-x^2}}
	\mathbf{1}_{(-|a|,|a|)}(x),
$$
where
$$\lambda:=
	|\alpha|^2-|\beta|^2+
	\frac{a\alpha\overline{b\beta}+\overline{a\alpha}b\beta}{|a|^2}.$$
\end{theorem}
By Konno's limit theorem, the support of $Z^\varphi$ is
$[-|a|,|a|]$. Accordingly, the location of the rescaled position
$$
\xi:=\frac{y}{n}
$$
relative to this support divides the asymptotic behavior of the quantum walk into three regions.
For the rescaled position $\xi$, we use the following terminology:

(a) If $|\xi|<|a|$,
then $\xi$ lies in the \emph{allowed region};
		
(b) If $|a|<|\xi|<1$,
then $\xi$ lies in the \emph{hidden region};
		
		(c) $\xi=\pm|a|$
are called the \emph{walls}. More precisely, positions near a wall can be written as
		$
		y=\pm |a|n+d
		$,
where $d$ denotes the displacement from the wall.

\begin{figure}[htbp]
	\centering
	\begin{subfigure}{0.48\linewidth}
		\centering
		\includegraphics[width=\linewidth]
		{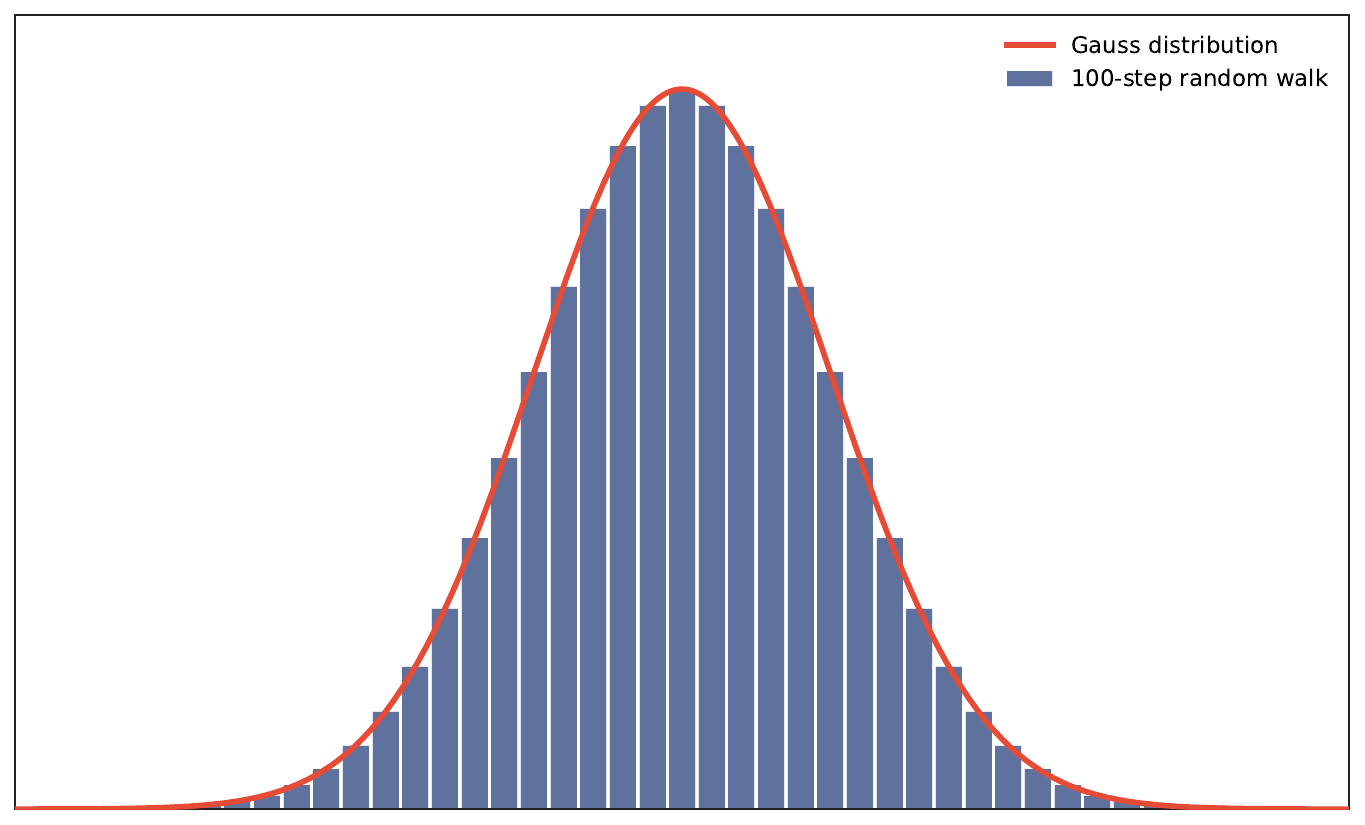}
		\caption{Classical random walk}
		\label{fig:gauss}
	\end{subfigure}
	\hfill
	\begin{subfigure}{0.48\linewidth}
		\centering
		\includegraphics[width=\linewidth]
		{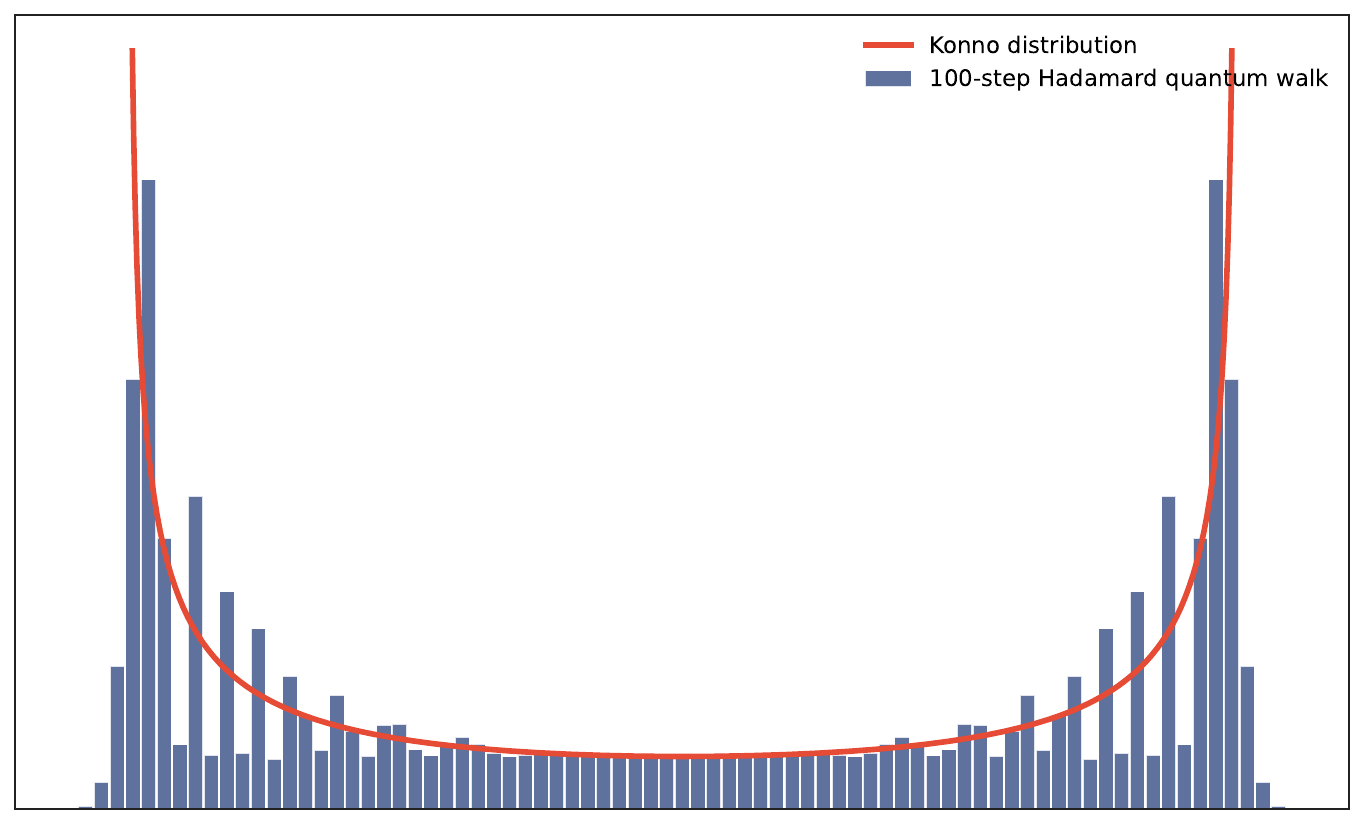}
		\caption{Hadamard quantum walk}
		\label{fig:konno}
	\end{subfigure}
	\caption{Comparison of classical and quantum walks.}
	\label{fig:comparison}
\end{figure}

\subsection{Integral Representation of Transition Amplitudes}
For $n\ge1$, define the matrix-valued function $\Xi_n(y)$ by
$$
\Xi_n(y)\varphi:=U^n(\delta_0\otimes\varphi)(y).
$$
Comparing the coefficients at position $y$ in the one-step evolution formula \eqref{演化} gives
\begin{equation}\label{递推}
	\Xi_{n+1}(y)=P\Xi_n(y+1)+Q\Xi_n(y-1).
\end{equation}

Consider the Laurent generating function
$
\widehat\Xi_n(z):=\sum_{y\in\Z}\Xi_n(y)z^y,
$
and define
$$
A(z):=Pz^{-1}+Qz.
$$
The recurrence relation \eqref{递推} yields
$
\widehat\Xi_{n+1}(z)=A(z)\widehat\Xi_n(z),
$
and hence
$
\widehat\Xi_n(z)=A(z)^n.
$
Since $\Xi_n(y)$ is the coefficient of the term $z^y$ in the Laurent generating function
$\widehat\Xi_n(z)$, Cauchy's coefficient formula gives
$$
	\Xi_n(y)=\frac1{2\pi i}\oint_C z^{-y-1}A(z)^nd z.
$$
Here $C$ is a closed contour winding once around the origin.

Thus, for any final internal state $\psi\in \mathbb{C}^2$, the transition amplitude is
$$
\A_{n,\psi}(y)
:=\langle U^n(\delta_0\otimes\varphi),\delta_y\otimes\psi\rangle_{\mathcal{H}}
=\langle \Xi_n(y)\varphi,\psi\rangle_{\mathbb{C}^2},
$$
and the position probability mass function is
$$
p_n(y)=|\mathcal A_{n,e_1}(y)|^2+|\mathcal A_{n,e_2}(y)|^2.
$$
Setting $\omega:=a/|a|$ and changing variables, we obtain
$$
	\mathcal A_{n,\psi}(y)
	=\frac{\omega^{-y}}{2\pi i}
	\oint_C z^{-y-1}
	\langle A(\omega z)^n\varphi,\psi\rangle_{\mathbb{C}^2} d z.
$$

For convenience, this paper restricts attention to unitary coin matrices of the form
$$A=\begin{pmatrix}
a&b\\
-\overline b&\overline a
\end{pmatrix}$$
Now consider the matrix
$
A(\omega z)
$,
Its characteristic equation is
$
\lambda^2-2|a|\phi(z)\lambda+1=0
$,
where $
\phi(z):=\frac12(z+z^{-1})$.
The two eigenvalues have product $1$ and are denoted by
$
\lambda(z)$, $\lambda(z)^{-1}$.

\section{Uniform Airy Asymptotics Near the Wall}
This section develops uniform Airy asymptotics for the position probability mass function $p_n(y)$ of a one-dimensional discrete-time quantum walk near the wall. We begin with the main result.
\begin{proposition}\label{airy估计}Let $0<c_1<c_2<+\infty$. Suppose that $d$ satisfies
	\begin{equation}\label{假设}
	c_1n^{\frac13}(\log n)^{\frac23}\le d\le c_2n^{\frac13}(\log n)^{\frac23}.
	\end{equation}
Then, for accessible lattice sites $y=|a|n+d$, as $n\to\infty$, the following estimate holds uniformly in $d$:
	\begin{equation}
	p_n(y)=2\alpha^2C_+n^{-\frac23}\Ai^2(\alpha n^{-\frac13}d)\bigl(1+o(1)\bigr).
	\end{equation}
\end{proposition}
To prove Proposition~\ref{airy估计}, we further decompose the transition amplitude $\A_{n,\psi}(y)$, separating the principal contribution near the wall from the contribution away from the degenerate stationary point $t=0$. We then analyze the phase and amplitude of the localized oscillatory integral, preparing the way for the uniform Airy asymptotics.

When $|z|=1$, the matrix $A(\omega z)$ is unitary, and the characteristic equation
$
\lambda^2-2|a|\phi(z)\lambda+1=0
$ has a nonzero discriminant everywhere.
Thus, on the unit circle $S^1$, we may choose the single-valued analytic branch
$$
\lambda(z)=|a|\phi(z)+i\sqrt{1-|a|^2\phi(z)^2}.
$$

Let $u(z)$ and $v(z)$ be unit eigenvectors corresponding to $\lambda(z)$ and $\lambda(z)^{-1}$, respectively. Set
$$
f_\psi(z):=\langle\varphi,u(z)\rangle_{\mathbb{C}^2}\langle u(z),\psi\rangle_{\mathbb{C}^2},
\qquad
g_\psi(z):=\langle\varphi,v(z)\rangle_{\mathbb{C}^2}\langle v(z),\psi\rangle_{\mathbb{C}^2}.
$$
The orthogonal spectral decomposition of the unitary matrix then gives
$$
\langle A(\omega z)^n\varphi,\psi\rangle_{\mathbb{C}^2}
=\lambda(z)^nf_\psi(z)+\lambda(z)^{-n}g_\psi(z).
$$

On the unit circle $S^1$, we have $\phi(e^{it})=\cos t$ and $|\lambda(e^{it})|=1$. Hence the eigenvalue can be parameterized as
$$
\lambda(e^{it})=e^{i\theta(t)},
\qquad
\theta(t):=\arccos(|a|\cos t).
$$
Define the oscillatory integral
$$
	J_{n,\psi}(y)
	:=\frac1{2\pi}\int_{-\pi}^{\pi}
	e^{-iyt+in\mu(t)}f_\psi(e^{it})dt.
$$

Since $\lambda(-z)=-\lambda(z)^{-1}$ and $f_\psi(-z)=g_\psi(z)$ for $z\in S^1$, the two terms can be combined. If $n+y$ is odd, then $\mathcal A_{n,\psi}(y)=0$; if $n+y$ is even, so that $y$ is accessible, then
$$
\mathcal A_{n,\psi}(y)
=2\omega^{-y}J_{n,\psi}(y).
$$

Next, set $y=|a|n+d$. Make the change of variables
$
t\mapsto\frac\pi2-t,
$
and define $
\varphi(t):=\theta\left(\frac\pi2-t\right)+|a|t$,
$\beta_n:=d/n$, and $\Phi_n(t):=\varphi(t)+\beta_nt$.
Then
$$
	J_{n,\psi}(y)
	=\frac{e^{-\frac{i\pi y}{2}}}{2\pi}
	\int_{-\frac\pi2}^{\frac{3\pi}{2}}
	e^{i n\Phi_n(t)}
	f_\psi(i e^{-i t})d t.
$$
Choose $\rho\in C_c^\infty(\R)$ such that $\rho(t)=1$ in a sufficiently small neighborhood of $t=0$. Decompose $J_{n,\psi}(y)$ as $J_{n,\psi}(y):=J_{n,1}(y)+J_{n,2}(y)$, where
$$J_{n,1}(y):=\frac{e^{-\frac{i\pi y}{2}}}{2\pi}
\int_{-\frac\pi2}^{\frac{3\pi}{2}} e^{i n\Phi_n(t)}
\rho(t)f_\psi(i e^{-i t})d t,$$
$$J_{n,2}(y):=\frac{e^{-\frac{i\pi y}{2}}}{2\pi}
\int_{-\frac\pi2}^{\frac{3\pi}{2}} e^{i n\Phi_n(t)}
\bigl(1-\rho(t)\bigr)f_\psi(i e^{-i t})d t.$$

We estimate $J_{n,1}(y)$ and $J_{n,2}(y)$ separately. $J_{n,1}(y)$ captures the principal contribution near the wall, while $J_{n,2}(y)$ represents the contribution away from the degenerate stationary point $t=0$.
\subsection{Estimate of $J_{n,1}(y)$}
Differentiating $\varphi$ gives $$\varphi(0)=\frac\pi2, \qquad \varphi'(0)=
\varphi''(0)=0, \qquad\varphi'''(0)=|a||b|^2>0.
$$ 
Thus, $t=0$
is a zero of order three of $\varphi(t)-\frac\pi2$.
Taylor's formula with integral remainder yields
$$\varphi(t)=\frac\pi2+t^3A(t),\qquad
A(t):=\frac12\int_0^1(1-s)^2\varphi'''(st)d s.
$$
Set $
B(t):=t(3A(t))^{\frac13}$. Then $B(0)=0$, $B'(0)>0$, and
$$
\varphi(t)=\frac\pi2+\frac{B(t)^3}{3}.
$$
Consequently, $B$ has a smooth inverse $B^{-1}$ near $t=0$.
Choose
the support of $\rho$ sufficiently small that $B'(t)>0$ throughout the support of $\rho$. We may therefore make the change of variables $t=B^{-1}(s)$ on the support of $\rho$, obtaining
$$
J_{n,1}(y)=\frac{e^{\frac{i\pi(n-y)}{2}}}{2\pi}
\int e^{i n\left(\frac{s^3}{3}+\beta_n B^{-1}(s)\right)}\mu(s)d s,
$$
where
$
\mu(s):=\rho(B^{-1}(s))
f_\psi(i e^{-i B^{-1}(s)})
(B^{-1})'(s).
$

Next, set
$$
\Phi(s,r):=\frac{s^3}{3}+rB^{-1}(s).
$$
Since
$
\Phi(0,0)
=
(\partial_s\Phi)(0,0)
=
(\partial_{ss}^2\Phi)(0,0)
=
0$,
and $
(\partial_{sss}^3\Phi)(0,0)=2,
$
Theorem 7.5.13 of \cite{Hormander1989}
 applies: in a neighborhood of $(s,r)=(0,0)$, there exist smooth real-valued functions
$T(s,r)$, $a(r)$, and $b(r)$ satisfying
$
a(0)=b(0)=T(0,0)=0$
and $(\partial_sT)(0,0)>0,
$
such that
$$
\Phi(s,r)
=
\frac13 T(s,r)^3
+
a(r)T(s,r)
+
b(r).
$$
Since $T(s,0)=s$, differentiation with respect to $r$, followed by setting $r=0$, gives
$$
B^{-1}(s)
=s^2\,\partial_rT(s,0)+a'(0)s+b'(0).
$$
As $s\to0$, we have $
B^{-1}(s)=\alpha s+O(s^2)$,
Comparing the linear and constant terms yields $a'(0)=\alpha:=\left ( \frac{2}{|a||b|^2}  \right )^{\frac{1}{3} }  $ and $b'(0)=0$.
Thus, as $r\to0$,
\begin{equation}\label{ab估计}
a(r)=\alpha r+O(r^2),
\qquad
b(r)=O(r^2).
\end{equation}
Since $\partial_sT(0,0)=1$, the transformation can be locally inverted near $(s,r)=(0,0)$ to give $
s=s(t,r)$.
Set $
\nu(t,r):=\mu(s(t,r))\partial_t s(t,r)$,
We then obtain
\begin{equation}\label{J1估计}
J_{n,1}(y)=\frac{e^{\frac{i\pi(n-y)}{2}}}{2\pi}e^{i nb(\beta_n)}
\int e^{i n\left(\frac{t^3}{3}+a(\beta_n)t\right)}\nu(t,\beta_n)d t.
\end{equation}

By the Malgrange preparation theorem (Theorem 7.5.6 in \cite{Hormander1989})
, there exist smooth functions $q(t,r)$, $c(r)$, and $d(r)$ such that
\begin{equation}\label{Malgrange分解}
\nu(t,r)=q(t,r)\bigl(t^2+a(r)\bigr)+c(r)t+d(r).
\end{equation}
Letting $(t,r)\to(0,0)$ gives $d(0)=\nu(0,0)=\mu(0)=\alpha f_\psi(i)$. Hence, as $r\to0$,
\begin{equation}\label{cd估计}
c(r)=O(1),
\qquad
d(r)=\alpha f_\psi(i)+O(r).
\end{equation}

Substituting \eqref{Malgrange分解} into \eqref{J1估计}, integrating by parts, and introducing $\chi\in C_c^\infty(\R)$, we obtain
\begin{equation}\label{J1}
\begin{aligned}
J_{n,1}(y)
=&
\frac{e^{\frac{i\pi(n-y)}{2}}}{2\pi}
e^{inb(\beta_n)}
\Bigg(c(\beta_n)
\int
te^{i n\left(\frac{t^3}{3}+a(\beta_n)t\right)}
\chi(t)dt+
d(\beta_n)
\int
e^{i n\left(\frac{t^3}{3}+a(\beta_n)t\right)}
\chi(t)dt
\\
&-
\frac{1}{in}
\int
e^{i n\left(\frac{t^3}{3}+a(\beta_n)t\right)}
\partial_t\bigl(\chi(t)q(t,\beta_n)\bigr)dt
\Bigg).
\end{aligned}
\end{equation}
For the first two integrals above, a change of variables and integration by parts give
\begin{equation}\label{积分1}
\begin{aligned}
\int
e^{in\left(\frac{t^3}{3}+a(\beta_n)t\right)}
\chi(t)dt=&
2\pi n^{-\frac13}
\Ai(n^{\frac23}a(\beta_n))
\\
&-n^{-\frac13}\int
e^{in\left(\frac{t^3}{3}+a(\beta_n)t\right)}
\bigl(1-\chi(n^{-\frac13}t)\bigr)dt,
\end{aligned}
\end{equation}
\begin{equation}\label{积分2}
\begin{aligned}
\int
te^{in\left(\frac{t^3}{3}+a(\beta_n)t\right)}
\chi(t)dt
=&
-2\pi i n^{-\frac23}
\Ai'(n^{\frac23}a(\beta_n))
\\
&-
n^{-\frac23}
\int
t	e^{in\left(\frac{t^3}{3}+a(\beta_n)t\right)}
\bigl(1-\chi(n^{-\frac13}t)\bigr)dt.
\end{aligned}
\end{equation}

The following lemma provides asymptotic estimates for the integral terms on the right-hand sides of \eqref{积分1} and \eqref{积分2}.
\begin{lemma}\label{参考引理}
Let $\{a_n\}_{n\ge1}$ be a real sequence such that, as $n\to\infty$,
	$a_n\to0.$
Let $0<\delta<c$ and $\epsilon>0$ satisfy
	$
\delta<1$ and
	$
	\delta+\epsilon<c-\epsilon
	$.
Suppose also that $\chi\in C_c^\infty(\R)$ satisfies $\chi(s)=1$ for $|s|\le \delta+\epsilon$ and $\chi(s)=0$ for $|s|\ge c-\epsilon$.
Then, as $n\to\infty$, the two oscillatory integrals
	$$
	\int
	e^{in\left(\frac{s^3}{3}+a_ns\right)}
	\bigl(1-\chi(s)\bigr)ds,
	\qquad
	\int
	se^{in\left(\frac{s^3}{3}+a_ns\right)}
	\bigl(1-\chi(s)\bigr)ds
	$$
are both $O(n^{-\infty})$.
\end{lemma}
The next lemma records the asymptotic estimates for the Airy function and its derivative that will be used below.
\begin{lemma}\label{airy}
As $x\to+\infty$, the Airy function and its derivative satisfy
	\begin{equation}\label{渐近估计}\Ai(x)= \frac{1}{2\sqrt{\pi} } x^{-\frac14} e^{-\frac23x^{\frac32} }\bigl (1+O(x^{-\frac32})  \bigr ),
	\end{equation}
	\begin{equation}\Ai'(x)= -\frac{1}{2\sqrt{\pi} } x^{\frac14} e^{-\frac23x^{\frac32} }\bigl (1+O(x^{-\frac32})  \bigr )  .\end{equation}
Furthermore, \begin{equation}\label{比值估计}
	\frac{\Ai'(x)}{\Ai(x)}=-x^{\frac12}+O(x^{-1}).
	\end{equation}
\end{lemma}

\begin{lemma}\label{主项估计}Suppose that $d$ satisfies \eqref{假设} and that $\chi\in C^\infty_c(\R)$ satisfies $\chi(t)=1$ in a neighborhood of $t=0$. Then, as $n\to\infty$, uniformly in $d$,
	\begin{equation}\label{主要估计1}
	\int
e^{in\left(\frac{t^3}{3}+a(\beta_n)t\right)}
	\chi(t)dt=2\pi n^{-\frac13}\Ai(\alpha n^{-\frac13}d)\bigl(1+o(1)\bigr),
	\end{equation}
	\begin{equation}\label{主要估计2}
	\int
	t	e^{in\left(\frac{t^3}{3}+a(\beta_n)t\right)}
	\chi(t)dt=o\bigl(n^{-\frac13}\Ai(\alpha n^{-\frac13}d)\bigr).
	\end{equation}
\end{lemma}
\begin{proof}
We first estimate the terms involving the Airy function in \eqref{积分1} and \eqref{积分2}.
	
Set $
	\delta_n
	:=
	n^{\frac23}a(\beta_n)
	-
	\alpha n^{-\frac13}d
	$.
A direct calculation using \eqref{ab估计} gives
\begin{equation}\label{做差估计}
	\delta_n
	=
	O\bigl(n^{-\frac23}(\log n)^{\frac43}\bigr).
\end{equation}
	
We now compare $\Ai(n^{\frac23}a(\beta_n))$
with
	$
	\Ai(\alpha n^{-\frac13}d)$.
Since $\Ai(x)>0$ for all $x>0$, logarithms are well defined. The fundamental theorem of calculus gives
$$
	\log
	\frac{
		\Ai(n^{\frac23}a(\beta_n))
	}{
		\Ai(\alpha n^{-\frac13}d)
	}
	=
	\int_{\alpha n^{-\frac13}d}^{n^{\frac23}a(\beta_n)}
	\frac{\Ai'(x)}{\Ai(x)}dx.
$$
For the integration variable $x\in[\alpha n^{-\frac13}d, n^{\frac23}a(\beta_n)]$,
we have
	$
	x
	\asymp
	\alpha n^{-\frac13}d
	\asymp
	(\log n)^{\frac23}
$ uniformly in $d$.
It follows from \eqref{比值估计} that
\begin{equation}\label{比值}
	\left|
	\frac{\Ai'(x)}{\Ai(x)}
	\right|
	\le
	C(\log n)^{\frac13}.
\end{equation}
Using the estimate for $\delta_n$ in \eqref{做差估计}, we therefore obtain
	$$
\log
\frac{
	\Ai(n^{\frac23}a(\beta_n))
}{
	\Ai(\alpha n^{-\frac13}d)
}
	=O\bigl(
	n^{-\frac23}(\log n)^{\frac53}
	\bigr)=
	o(1).$$
Exponentiating both sides and using $e^{o(1)}=1+o(1)$, we conclude that
	$$
	 n^{-\frac13}\Ai(n^{\frac23}a(\beta_n))
	=
	n^{-\frac13}\Ai(\alpha n^{-\frac13}d)
	\bigl(1+o(1)\bigr).
	$$
Moreover, another application of \eqref{比值} yields
	$$n^{-\frac23}\Ai'(n^{\frac23}a(\beta_n))=O\bigl (n^{-\frac23}(\log n)^{\frac13}\Ai(\alpha n^{-\frac13}d)\bigr)
	=o\bigl(
	n^{-\frac13}
	\Ai(\alpha n^{-\frac13}d)
	\bigr).$$
	
On the other hand, Lemma~\ref{参考引理} shows that, for every fixed $N$, the remaining integral terms on the right-hand sides of \eqref{积分1} and \eqref{积分2} are
$O(n^{-N})$ uniformly in $d$. Together with the Airy asymptotics \eqref{渐近估计}, this gives
	$$\frac{|O(n^{-N})|}{n^{-\frac13}\Ai(\alpha n^{-\frac13}d)}\le
		C_N
		n^{-N+\frac13+\frac23(\alpha c_2)^{\frac32}}
		(\log n)^{\frac16}. $$
We may therefore choose $N>\frac13+\frac23(\alpha c_2)^{\frac32}$ sufficiently large that $$O(n^{-N})=o\bigl(
		n^{-\frac13}
		\Ai(\alpha n^{-\frac13}d)
		\bigr).$$ 
		
Combining these estimates proves \eqref{主要估计1} and \eqref{主要估计2}.
\end{proof}
\begin{lemma}\label{余项}
Suppose that $d$ satisfies \eqref{假设}.
Then, as $n\to\infty$, uniformly in $d$,
\begin{equation}\label{Rq估计}
	R_q(n):=-
	\frac{1}{in}
	\int
	e^{in(t^3/3+a(\beta_n)t)}
	\partial_t\bigl(\chi(t)q(t,\beta_n)\bigr)dt=o\bigl(
	n^{-\frac13}
	\Ai(\alpha n^{-\frac13}d)
	\bigr).
\end{equation}
\end{lemma}
\begin{proof}
Since
		$\nu_1(t,\beta_n):=
		\partial_t\bigl(\chi(t)q(t,\beta_n)\bigr)
		$
is still smooth in $(t,\beta_n)$,
we apply the Malgrange decomposition successively to $\nu_1$. Specifically, in a fixed neighborhood of $t=0$, we may write
		$$
		\nu_j(t,\beta_n)
		=
		q_j(t,\beta_n)\bigl(t^2+a(\beta_n)\bigr)
		+c_j(\beta_n)t+d_j(\beta_n).
		$$
Choose corresponding cutoff functions $\chi_j\in C_c^\infty(\mathbb R)$ supported in this neighborhood and equal to $1$ near $t=0$, and define recursively
		$$
		\nu_{j+1}(t,\beta_n)
		:=
		\partial_t\bigl(\chi_j(t)q_j(t,\beta_n)\bigr).
		$$
		
After $N$ successive applications of this decomposition and integration by parts, we obtain
\begin{equation}\label{余项估计}
		\begin{aligned}
		R_q(n)
		=
		\sum_{j=1}^{N}
		\left(-\frac{1}{in}\right)^j
		\Bigg[
		&c_j(\beta_n)
		\int te^{in\left(\frac{t^3}{3}+a(\beta_n)t\right)}\chi_j(t)dt\\
		+&
		d_j(\beta_n)
		\int e^{in\left(\frac{t^3}{3}+a(\beta_n)t\right)}\chi_j(t)dt
		\Bigg]
		+O(n^{-N-1}),
		\end{aligned}
\end{equation}
where the remainder is uniform in $d$.
		
The argument used in Lemma~\ref{主项估计} gives, for each fixed $j$,
		$$
		\int e^{in\left(\frac{t^3}{3}+a(\beta_n)t\right)}
		\chi_j(t)
		=
		O\bigl(n^{-\frac13}\Ai(\alpha n^{-\frac13}d)\bigr),
$$$$
		\int te^{in\left(\frac{t^3}{3}+a(\beta_n)t\right)}
		\chi_j(t)
		=
		o\left(n^{-\frac13}\Ai(\alpha n^{-\frac13}d)\right).
		$$
Since $c_j(\beta_n)$ and $d_j(\beta_n)$ are bounded, the finite sum above is
		$$
		o\bigl(n^{-\frac13}\Ai(\alpha n^{-\frac13}d)\bigr).
		$$
		
Finally, choosing $N$ sufficiently large, the remainder estimate gives
		$$
		O(n^{-N-1})
		=
		o\bigl(n^{-\frac13}\Ai(\alpha n^{-\frac13}d)\bigr).
		$$
		
This proves \eqref{Rq估计}.
\end{proof}
\begin{lemma}
Suppose that $d$ satisfies \eqref{假设}.
Then, as $n\to\infty$, uniformly in $d$,
	$$J_{n,1}(y)=e^{\frac{i\pi(n-y)}{2}}\alpha f_\psi(i)n^{-\frac13}\Ai(\alpha n^{-\frac13}d)\bigl(1+o(1)\bigr).$$
\end{lemma}
\begin{proof}By \eqref{ab估计} and \eqref{cd估计},
	$$e^{inb(\beta_n)}=1+o(1),\qquad
	c(\beta_n)=O(1), \qquad d(\beta_n)=\alpha f_\psi(i)+o(1).$$
Combining lemma~\ref{主项估计} and lemma~\ref{余项} and substituting into \eqref{J1} proves the result.
\end{proof}
\subsection{Estimate of $J_{n,2}(y)$}
We now estimate the integral $J_{n,2}(y)$ away from the degenerate stationary point $t=0$.
\begin{lemma}
Suppose that $d$ satisfies \eqref{假设}.
Then, as $n\to\infty$, uniformly in $d$,
\begin{equation}\label{J2}
	J_{n,2}(y)
	=
	o\bigl(
	n^{-\frac13}
	\Ai(\alpha n^{-\frac13}d)\bigr).
\end{equation}
\end{lemma}
\begin{proof}	
Since $\rho(t)=1$ in a neighborhood of $t=0$,
the function $1-\rho$ vanishes there. Thus,
	$$
	K_\rho
	:=
	\operatorname{supp}(1-\rho)
	\cap
	\left[-\frac{\pi}{2},\frac{3\pi}{2}\right]
	$$
is separated from $t=0$ by a positive distance. Moreover, $K_\rho$ is compact and
$\varphi'(t)$ has no zeros on $K_\rho$, so there exists a constant $m>0$ such that
	$$
	|\varphi'(t)|
	\ge m,
	\qquad
	t\in K_\rho.
	$$
Since
	$
	\beta_n
	\to0
$ uniformly in $d$, for sufficiently large $n$ we have
	$
	|\beta_n|
	\le\frac m2
$. Consequently, for every $t\in K_\rho$,
	$$
	|\Phi_n'(t)|\ge|\varphi'(t)|-|\beta_n|\ge
	m-\frac m2
	=
	\frac m2.
	$$
	
Furthermore, for all $k\ge2$,
	$\Phi_n^{(k)}(t)=\varphi^{(k)}(t)
	$.
Since $\varphi$ is smooth on the closed interval $\left[-\frac{\pi}{2},\frac{3\pi}{2}\right]$,
for every $k\ge2$ there exists a constant
$C_k>0$, independent of $n$ and $d$, such that
	$$
	\sup_{t\in K_\rho}
	|\Phi_n^{(k)}(t)|
	\le C_k.
	$$
	
We now integrate $J_{n,2}(y)$ by parts.
A single integration by parts gives
	$$
	\int_{-\frac\pi2}^{\frac{3\pi}{2}}
	e^{in\Phi_n(t)}F(t)\,dt
	=
	\frac{1}{in}
	\left[
	e^{in\Phi_n(t)}
	\frac{F(t)}{\Phi_n'(t)}
	\right] _{-\frac\pi2}^{\frac{3\pi}{2}}
	-
	\frac{1}{in}
	\int_{-\frac\pi2}^{\frac{3\pi}{2}}
	e^{in\Phi_n(t)}
	\frac{d}{dt}
	\left(
	\frac{F(t)}{\Phi_n'(t)}
	\right)
	dt.
	$$
Here $F(t):=\bigl(1-\rho(t)\bigr)f_\psi(i e^{-i t})$. Note that
	$
F\left(-\frac\pi2\right)=F\left(\frac{3\pi}{2}\right)$, and both $e^{in\Phi_n(t)}$
and $
	\Phi_n'(t)
	$
are $2\pi$-periodic.
Hence the boundary term satisfies
	$$
	\left[
	e^{in\Phi_n(t)}
	\frac{F(t)}{\Phi_n'(t)}
	\right]_{-\frac\pi2}^{\frac{3\pi}{2}}
	=0.
	$$
Define the differential operator
	$
	\mathcal L_n F
	:=
	-\frac{d}{dt}
	\left(
	\frac{F}{\Phi_n'}
	\right).
	$
After one integration by parts, we thus have
	$$
	\int_{-\frac\pi2}^{\frac{3\pi}{2}}
	e^{in\Phi_n(t)}F(t)dt
	=
	\frac{1}{in}
	\int_{-\frac\pi2}^{\frac{3\pi}{2}}
	e^{in\Phi_n(t)}
	\mathcal L_nF(t)dt.
	$$
Iterating this procedure $N$ times yields
	
	\begin{equation}\label{eq:J2-N-IBP}
	\int_{-\frac\pi2}^{\frac{3\pi}{2}}
	e^{in\Phi_n(t)}F(t)dt
	=
	\frac{1}{(in)^N}
	\int_{-\frac\pi2}^{\frac{3\pi}{2}}
	e^{in\Phi_n(t)}
	\mathcal L_n^N F(t)dt.
	\end{equation}
For each fixed $N\ge1$,
the function $\mathcal L_n^NF$ is a finite linear combination of terms of the form
	$$
	\frac{
		\partial_t^{j_0}F(t)
		\prod_{k=1}^{m}
		\partial_t^{j_k}\Phi_n'(t)
	}{
		\left(\Phi_n'(t)\right)^l
	}
	$$
where $j_k,l$ depend only on $N$.
Therefore, there exists a constant $C_N>0$, independent of $n$ and $d$,
such that
	$$
	\sup_{t\in K}
	|\mathcal L_n^NF(t)|
	\le C_N.
	$$
It follows from \eqref{eq:J2-N-IBP} that
	$$
	\left|
	\int_{-\frac\pi2}^{\frac{3\pi}{2}}
	e^{in\Phi_n(t)}F(t)\,dt
	\right|
	\le
	C_Nn^{-N}.
	$$
Thus,
	$
	J_{n,2}(y)=O(n^{-N})
	$.
Taking $N$ sufficiently large proves \eqref{J2}.
\end{proof}

Combining the preceding estimates with $J_{n,\psi}(y)=J_{n,1}(y)+J_{n,2}(y)$, we obtain
$$J_{n,\psi}(y)=e^{i\frac{\pi(n-y)}{2}}\alpha f_\psi(i)n^{-\frac13}\Ai(\alpha n^{-\frac13}d)\bigl(1+o(1)\bigr).$$
For accessible lattice sites $y$,
$$
\mathcal A_{n,\psi}(y)
=2\omega^{-y}e^{i\frac{\pi(n-y)}{2}}\alpha f_\psi(i)n^{-\frac13}\Ai(\alpha n^{-\frac13}d)\bigl(1+o(1)\bigr).
$$
Summing over $\psi=e_1,e_2$ and setting
$
C_+:=2\left(|f_{e_1}(i)|^2+|f_{e_2}(i)|^2\right)>0
$,
we obtain
$$	p_n(y)=2\alpha^2C_+n^{-\frac23}\Ai^2(\alpha n^{-\frac13}d)\bigl(1+o(1)\bigr).$$
This establishes the uniform Airy-type asymptotic formula for the probability mass function near the wall, and hence proves Proposition~\ref{airy估计}.
\section{Large Deviation Estimates in the Hidden Region Near the Wall}
In contrast to the wall region, when the rescaled position satisfies $|\xi|>|a|$, the phase has no stationary points on the unit circle if the integration contour is kept as $C=S^1$. The stationary phase method therefore cannot directly extract the leading asymptotic contribution in the hidden region. We instead choose appropriate branch cuts to specify analytic branches of the eigenvalues and obtain a new representation of the transition amplitude through the spectral decomposition of the matrix function. We then choose an integration contour adapted to the stationary points of the phase, providing the basis for the large deviation estimates below.

When
$
|z|\neq1
$
, the matrix $A(\omega z)$ is no longer unitary, so the orthogonal spectral decomposition on the unit circle no longer applies. On the other hand, when

$$
\phi(z)=\pm\frac{1}{|a|},
$$
that is,
$$
z=\pm\frac{1-|b|}{|a|},
\qquad
z=\pm\frac{1+|b|}{|a|}.
$$
the two eigenvalues coalesce at $\lambda=1$ or $\lambda=-1$. In the nondegenerate case $ab\neq0$, we have $A(\omega z)\neq\pm I$, so $A(\omega z)$ is not diagonalizable at these points. Moreover, the formula
$$
\lambda(z)
=
|a|\phi(z)+ i\sqrt{1-|a|^2\phi(z)^2}
$$
shows that these spectral degeneracies are also square-root branch points of the analytic eigenvalue branches. To ensure the validity of the spectral decomposition and select single-valued analytic eigenvalue branches in the complex plane, we must avoid these branch points and introduce suitable branch cuts.
To this end, define
$$
D
:=
\mathbb C\setminus
\left\{
x\in\R:
|x|\le\frac{1-|b|}{|a|}
\ \text{or}\
|x|\ge\frac{1+|b|}{|a|}
\right\}.
$$
On $D$, a single-valued analytic branch of the square root can be chosen so that $\lambda(z)$ is holomorphic on $D$, and the two eigenvalues of $A(\omega z)$ are $\lambda(z)$ and $\lambda(z)^{-1}$. Let $u(z)$ and $v(z)$ be corresponding eigenvectors, so that
$$
A(\omega z)u(z)=\lambda(z)u(z),
\qquad
A(\omega z)v(z)=\lambda(z)^{-1}v(z).
$$
Since $A(\omega z)$ is generally not normal, $u(z)$ and $v(z)$ need not be orthogonal, but they form a basis of $\mathbb C^2$. Thus, $\varphi\in\mathbb C^2$ can be written as
$
\varphi=\varphi_1(z)u(z)+\varphi_2(z)v(z),
$
and hence
$$
A(\omega z)^n\varphi
=
\lambda(z)^n\varphi_1(z)u(z)
+
\lambda(z)^{-n}\varphi_2(z)v(z).
$$

On the other hand, the transition amplitude has the integral representation
$$
\left\langle
U^n(\delta_0\otimes\varphi),
\delta_y\otimes\psi
\right\rangle_\mathcal{H}
=
\frac{\omega^{-y}}{2\pi i}
\oint_C
z^{-y-1}
\left\langle
A(\omega z)^n\varphi,\psi
\right\rangle_{\mathbb{C} ^2}
dz,
$$
where $C$ is a closed contour in the corresponding domain of analyticity $D$ that winds once around the origin.
Substituting the spectral decomposition above gives
$$
\left\langle
A(\omega z)^n\varphi,\psi
\right\rangle_\mathcal{H} 
=
\lambda(z)^n
\varphi_1(z)
\langle u(z),\psi\rangle_{\mathbb{C} ^2}
+
\lambda(z)^{-n}
\varphi_2(z)
\langle v(z),\psi\rangle_{\mathbb{C} ^2}.
$$
Set
$
f_\psi(z)
:=
\varphi_1(z)\langle u(z),\psi\rangle_{\mathbb{C} ^2}$,
$
g_\psi(z)
:=
\varphi_2(z)\langle v(z),\psi\rangle_{\mathbb{C} ^2}
$,
Then the transition amplitude decomposes as
$$
\left\langle
U^n(\delta_0\otimes\varphi),
\delta_y\otimes\psi
\right\rangle_\mathcal{H}
=
\omega^{-y}\bigl(I_{n,1}(y)+I_{n,2}(y)\bigr),
$$
where
$$
I_{n,1}(y)
:=
\frac{1}{2\pi i}
\oint_C
z^{-y-1}\lambda(z)^n f_\psi(z)dz,
\qquad
I_{n,2}(y)
:=
\frac{1}{2\pi i}
\oint_C
z^{-y-1}\lambda(z)^{-n}g_\psi(z)dz.
$$

Define
$$
D(\xi)
:=
\frac{
	|b|+\sqrt{\xi^2-|a|^2}
}{
	\sqrt{1-\xi^2}
},
\qquad
r(\xi)
:=
\frac{
	|b|\xi+\sqrt{\xi^2-|a|^2}
}{
	|a|\sqrt{1-\xi^2}
},
$$
and
$$H_Q(\xi):=2\xi\log r(\xi)-2\log D(\xi).$$
\begin{proposition}\label{大偏差估计}
There exist $\delta_0>0$ and a constant $C>0$ such that, for all sufficiently large $n$ and all accessible lattice sites $y$ satisfying
$$|a|<\frac{y}{n}\le|a|+\delta_0 ,$$
we have
$$p_n(y)
\le
C
e^{-nH_Q\left(\frac yn\right)}.$$
\end{proposition}

\begin{proof}

When
$|a|<\xi<\frac{1}{\sqrt{1+b^2} } $, we have
$1<r(\xi)<\frac{1+|b|}{|a|} $. Hence the
circle $$
C_\xi: z(t):=r(\xi)e^{it},\quad
-\pi\le t\le\pi
$$ lies in the domain on which $\lambda(z)$ is single-valued and analytic,
and we may write $I_1(n)$ as

\begin{equation}\label{eq:IB1-HQ}
I_{n,1}(y)
=
\frac{e^{-\frac{nH_Q(\xi)}{2}}}{2\pi}
\int_{-\pi}^{\pi}
e^{-iyt}\left [ \frac{\lambda(r(\xi)e^{it})}{D(\xi)}  \right ] ^n
f_\psi(r(\xi)e^{it})dt.
\end{equation}
The lemma 4.5 in \cite{SunadaTate2012} gives
$$|\lambda(r(\xi)e^{it})|\le D(\xi).$$
Using \eqref{eq:IB1-HQ},
we obtain
$$
|I_{n,1}(y)|
\le
\frac{e^{-\frac{nH_Q(\xi)}{2}}}{2\pi}
\int_{-\pi}^{\pi}
|f_\psi(r(\xi)e^{it})|dt.
$$
Choose $\delta_0>0$ sufficiently small that all circles corresponding to
$$
|a|\le\xi\le |a|+\delta_0<\frac{1}{\sqrt{1+b^2} },
$$
lie in the domain of analyticity of $\lambda(z)$.
Since $f_\psi$ is continuous on the corresponding compact set, there exists a constant $C_\psi>0$
such that
$$
\sup_{|a|<\xi\le |a|+\delta_0}
\sup_{-\pi\le t\le\pi}
|f_\psi(r(\xi)e^{it})|
\le C_\psi.
$$
Therefore,
$$
|I_{n,1}(y)|
\le
C_\psi e^{-\frac{nH_Q(\xi)}{2}}.
$$
Since, on the circle $C_\xi$,
$
\lambda(-z)=-\lambda(z)^{-1}$ and
$f_\psi(-z)=g_\psi(z)$, for accessible sites $y$ we have
$$
I_{n,2}(y)
=
I_{n,1}(y).
$$
Combining and summing over
$
\psi=e_1,e_2
$
gives
$$
p_n(y)
\le
C
e^{-nH_Q\left(\frac yn\right)}.
$$
\end{proof}
\begin{corollary}\label{大偏差推论}Set $
	\kappa
	=
	\frac43\alpha^{\frac32}
$. For every $\epsilon\in(0,\kappa)$, there exists $\delta_0>0$ such that
	$$p_n(|a|n+d)\le C\exp\left \{-(\kappa-\epsilon) \frac{d^{\frac32}}{n^{\frac12}}  \right \}, \qquad 0<d<\delta_0n. $$
\end{corollary}
\begin{proof}
By definition,
	$$H_Q''(|a|+\delta)=\frac{2|b|}{\left ( 1-(|a|+\delta)^2 \right )\sqrt{(|a|+\delta)^2-|a|^2}  } =\frac34\kappa \delta ^{-\frac12} \bigl ( 1+O(\delta) \bigr ) .$$
Since $H_Q(|a|+)=0$ and $H_Q'(|a|+)=2\log r(|a|+)=0$, integrating twice gives
	$$H_Q'(|a|+\delta)=\int_{0}^{\delta}H_Q''(|a|+u)du=\frac32 \kappa \delta ^{\frac12}+O(\delta^{\frac32}),$$
and then
		$$H_Q(|a|+\delta)=\int_{0}^{\delta}H_Q'(|a|+u)du=\kappa \delta ^{\frac32}+O(\delta^{\frac52}). $$
For any prescribed
$
\epsilon\in(0,\kappa)
$,
we may choose $\delta_0>0$ sufficiently small that, whenever
$
0<\delta\le\delta_0
$
, we have
\begin{equation}\label{eq:HQ-lower-near-wall}
H_Q(|a|+\delta)
\ge
(\kappa-\epsilon)\delta^{\frac32}.
\end{equation}
Now set
$
y=|a|n+d$,
$
0<d\le\delta_0 n.
$
Proposition~\ref{大偏差估计} and
\eqref{eq:HQ-lower-near-wall},
then yield
\begin{equation}\label{eq:near-hidden-final}
p_n(|a|n+d)
\le
C
\exp
\left\{
-(\kappa-\epsilon)
\frac{d^{3/2}}{n^{1/2}}
\right\}.
\end{equation}
\end{proof}

\section{Exponential Decay Estimates in the Hidden Region Away from the Wall}
\begin{lemma}\label{3估计1}
For any $0<\delta_0<\delta_1<1-|a|$, there exist constants $C, c>0$ such that, for all sufficiently large $n$ and all accessible lattice sites $y$ satisfying
	$$|a|+\delta_0\le\frac yn\le1-\delta_1$$
we have
	$$p_n(y)\le Ce^{-cn}.$$
	\end{lemma}
\begin{proof}
First consider the compact subset of the hidden region
$
K:=[|a|+\delta_0,1-\delta_1]
$.
Since $K\Subset(|a|,1)$, the preceding large deviation estimate in the hidden region implies that there exists a constant
$C_1>0$ such that
$$
p_n(y)
\le
C_1
\exp\left\{
-nH_Q\left(\frac{y}{n}\right)
\right\}
$$
uniformly for $y/n\in K$.

On the other hand, $H_Q$ is continuous and strictly positive on $(|a|,1)$, so
$$
m_K:=
\min_{\xi\in K}H_Q(\xi)
>0.
$$
It follows that
$$
p_n(y)
\le
C_1e^{-m_Kn}.
$$
Choose any $0<c_1<m_K$. For sufficiently large $n$,
$
e^{-m_Kn}
\le
e^{-c_1n},
$
and hence
$$
p_n(y)
\le
C_1e^{-c_1n},
\qquad
|a|+\delta_0
\le
\frac{y}{n}
\le
1-\delta_1.
$$
\end{proof}
\begin{lemma}\label{3估计2}There exist $0<\delta_1<1-|a|$ and constants $C, c>0$ such that, for all sufficiently large $n$ and all accessible lattice sites $y$ satisfying
	$$1-\delta_1\le\frac yn\le1$$
we have
	$$p_n(y)\le Ce^{-cn}.$$
\end{lemma}

\begin{proof}
	
By the recurrence relation \eqref{递推}, for an accessible site $y$,
	$$\Xi_n(y)=\sum_{M_j\in\{  P,Q \} }M_n\cdots M_1.$$	

Write $P$ and $Q$ as rank-one matrices,
	$
	P=u_1e_1^T$,
	$
	Q=u_2e_2^T$,
where $u_1:=(a,-\bar{b} )^T$ and $u_2:=(b,\bar{a} )^T$.
If
	$
	M_j=u_{\sigma_j}e_{\sigma_j}^*,
	$
then
	$$
	M_n\cdots M_1
	=
	u_{\sigma_n}
	\left(
	\prod_{j=1}^{n-1}
	e_{\sigma_{j+1}}^*u_{\sigma_j}
	\right)
	e_{\sigma_1}^*.
	$$
Since
	$
	|e_{\sigma_{j+1}}^*u_{\sigma_j}|
	\in
	\{|a|,|b|\},
	$
setting $
	\rho:=\max\{|a|,|b|\}<1,
	$
gives
	$$
	\|M_n\cdots M_1\|
	\le
	\rho^{n-1}.
	$$
For a given accessible site $y$, set
	$
	k:=\frac{n-y}{2}$.
Every path of length $n$ ending at $y$
contains exactly $k$ factors $P$ and $n-k$ factors $Q$. There are
	$
	\binom{n}{k}
	$
such paths, and therefore
	$$
	\|\Xi_n(y)\|
	\le
	\binom{n}{k}\rho^{n-1}.
	$$
	
Let
	$
	s
	:=
	k/n
	=
	(1-y/n)/2
	$
and denote the binary entropy function by
	$
	h(s)
	:=
	-s\log s-(1-s)\log(1-s)
	$,
with the convention $h(0)=0$. The standard binomial estimate gives
	$
	\binom{n}{k}
	\le
	e^{nh(s)}
	$.
Hence,
	$$
	p_n(y)
	\le
	\rho^{-2}
	\exp\left\{
	2n\bigl(h(s)+\log\rho\bigr)
	\right\}
	.$$
	
As $s\to 0$,
	$
	h(s)\to0$.
Since $\log\rho<0$, there exists $\delta_1>0$ such that
	$$
	h\left(\frac{\delta_1}{2}\right)
	<
	-\frac12\log\rho.
	$$
Moreover, $h$ is increasing on $[0,1/2]$, so for all
$0\le s\le\delta_1/2$,
	$$
	h(s)+\log\rho
	\le
	\frac12\log\rho
	<0.
	$$
Consequently,
	$$
	p_n(y)
	\le
	\rho^{-2}e^{n\log\rho}
	=
	Ce^{-cn},
	$$
where $C:=\rho^{-2}$ and $c:=-\log\rho>0$.
\end{proof}
\begin{corollary}\label{S3n}
Given $\delta_0>0$, there exist $C$, $c>0$ such that
	$$\sum_{y/n\ge|a|+\delta_0}p_n(y)\le Cne^{-cn}.$$
	\end{corollary}
\begin{proof}Fix $\delta_1$ as in Lemma~\ref{3估计2}, and choose $\delta_0$ so that $|a|+\delta_0<1-\delta_1$. Apply lemma~\ref{3估计1} and lemma~\ref{3估计2} on the intervals $[|a|+\delta_0, 1-\delta_1]$ and
$[1-\delta_1,1]$, respectively. Since each interval contains at most $n+1$ lattice sites, summation proves the claim.
	\end{proof}

\section{Logarithmic Laws for Discrete-Time Quantum Walks}
\begin{lemma}\label{平方尾估计}
As $R\to+\infty$, the square of the Airy function satisfies the tail integral estimate
	\begin{equation}\int_{R}^{+\infty} \Ai^2(x)dx=\frac{1}{8\pi R} e^{-\frac43R^{3/2}}\left (1+O(R^{-3/2})  \right ) .\end{equation}
\end{lemma}

\begin{proof}
The asymptotic formula \eqref{渐近估计} gives
$$
\Ai^2(x)
=
\frac{1}{4\pi}x^{-1/2}
e^{-\frac43x^{3/2}}
\left(1+O(x^{-3/2})\right).
$$
Integration by parts yields
\begin{equation}\label{分部积分}
\begin{aligned}
\int_R^{+\infty} x^{-1/2}e^{-\frac43x^{3/2}}dx
&=-\frac12\int_R^{+\infty}
x^{-1}d\left(e^{-\frac43x^{3/2}}\right)\\
&=\frac{1}{2R}e^{-\frac43R^{3/2}}
-\frac12\int_R^{+\infty} x^{-2}e^{-\frac43x^{3/2}}dx.
\end{aligned}
\end{equation}
Since
$$
0\le
\int_R^{+\infty} x^{-2}e^{-\frac43x^{3/2}}\,dx
\le
\frac12R^{-5/2}e^{-\frac43R^{3/2}},
$$
substitution into \eqref{分部积分} gives
$$
\int_R^{+\infty} x^{-1/2}e^{-\frac43x^{3/2}}\,dx
=
\frac{1}{2R}e^{-\frac43R^{3/2}}
\left(1+O(R^{-3/2})\right).
$$
Consequently, for sufficiently large $R$,
$$
\begin{aligned}
\left|
\int_R^{+\infty}
x^{-1/2}e^{-\frac43x^{3/2}}
O(x^{-3/2})dx
\right|
&\le
CR^{-3/2}
\int_R^{+\infty}
x^{-1/2}e^{-\frac43x^{3/2}}\,dx\\
&=O\left(R^{-5/2}e^{-\frac43R^{3/2}}\right).
\end{aligned}
$$
Finally, combining the two error estimates yields
$$\begin{aligned}
\int_R^{+\infty}\Ai^2(x)dx
&=
\frac{1}{4\pi}
\int_R^{+\infty}
x^{-1/2}e^{-\frac43x^{3/2}}
\left(1+O(x^{-3/2})\right)dx\\
&=
\frac{1}{8\pi R}
e^{-\frac43R^{3/2}}
\left(1+O(R^{-3/2})\right),
\qquad R\to+\infty.
\end{aligned}$$
\end{proof}

\begin{lemma}
Let $0<c<M<+\infty$.
For each $n$, let
	$$
	d_{n,0}<d_{n,1}<\cdots<d_{n,N_n}
	$$
denote all displacements in the interval
	$
	[c\sigma_n,M\sigma_n]
	$
for which $y_{n,j}:=|a|n+d_{n,j}$ is an accessible lattice site. Then
	\begin{equation}\label{eq:scaled-Riemann}
	\Delta_n
	\sum_{j=0}^{N_n}
	\Ai^2(x_{n,j})
	\sim
	\int_{\alpha c(\log n)^{2/3}}^{\alpha M(\log n)^{2/3}}
	\Ai^2(x)\,dx.
	\end{equation}
Here $x_{n,j}:=\alpha n^{-1/3}d_{n,j}$ and $\Delta_n:=x_{n,j+1}-x_{n,j}=2\alpha n^{-\frac13}$.
\end{lemma}
\begin{proof}
% Since $d_{n,0}$ and $d_{n,N_n}$ are the displacements of the first and last accessible sites near the endpoints of the given interval, respectively, we have
%	$$
%	d_{n,0}
%	=
%c\sigma_n+O(1),
%	\qquad
%	d_{n,N_n}
%	=
%	M\sigma_n+O(1).
%	$$
% Hence
%	$$
%	x_{n,0}
%	=
%	\alpha c(\log n)^{2/3}
%	+
%	O(n^{-1/3}),
%	$$
% and
%	$$
%	x_{n,N_n}
%	=
%	\alpha M(\log n)^{2/3}
%	+
%	O(n^{-1/3}).
%	$$
	
The asymptotic expansion of the Airy function at positive infinity gives
	$$
	\frac{d}{dx}\log\Ai^2(x)
	=
	2\frac{\Ai'(x)}{\Ai(x)}
	=
	-2x^{1/2}(1+o(1)).
	$$
Thus, for
	$
	x\in
	\left[
	\alpha c(\log n)^{2/3},
	\alpha M(\log n)^{2/3}
	\right]
	$
we have uniformly
	$$
	\left|
	\frac{d}{dx}\log\Ai^2(x)
	\right|
	\le
	C(\log n)^{1/3}
	$$
for some constant $C>0$. Hence, on each grid interval of length $\Delta_n$,
	$$
	\left|
	\log
	\frac{\Ai^2(x)}
	{\Ai^2(x_{n,j})}
	\right|
	\le
	C(\log n)^{1/3}\Delta_n
	=
	O\left(
	n^{-1/3}(\log n)^{1/3}
	\right)
	=
	o(1),
	$$
uniformly in $j$. It follows that
	$$
	\Ai^2(x)
	=
	\Ai^2(x_{n,j})(1+o(1))
	$$
uniformly on each grid interval. Therefore,
	$$
	\int_{x_{n,j}}^{x_{n,j+1}}
	\Ai^2(x)dx
	=
	\Delta_n\Ai^2(x_{n,j})(1+o(1)).
	$$
Summing over $j$ gives
	$$
	\Delta_n
	\sum_{j=0}^{N_n-1}
	\Ai^2(x_{n,j})
	=
	(1+o(1))
	\int_{x_{n,0}}^{x_{n,N_n}}
	\Ai^2(x)dx.
	$$
	
We next account for the discrepancies at the endpoints of the integration interval.
The function $\Ai(x)$ is positive and decreasing on the interval under consideration. Since
	$$
	0\le x_{n,0}-a_n<\Delta_n,
	\qquad
	0\le b_n-x_{n,N_n}<\Delta_n,
	$$
we have
	$$
	\begin{aligned}
	0
	&\le
	\int_{a_n}^{b_n}\Ai^2(x)dx
	-
	\int_{x_{n,0}}^{x_{n,N_n}}\Ai^2(x)dx
	\\
	&=
	\int_{a_n}^{x_{n,0}}\Ai^2(x)dx
	+
	\int_{x_{n,N_n}}^{b_n}\Ai^2(x)dx
	\\
	&\le
	2\Delta_n\Ai^2(a_n).
	\end{aligned}
	$$
	
The asymptotic formulas for the Airy function and its tail integral yield
	$$
	\frac{
		\Delta_n\Ai^2(a_n)
	}{
		\displaystyle
		\int_{a_n}^{b_n}\Ai^2(x)dx
	}
	=
	O\left(\Delta_n a_n^{1/2}\right)
	=
	O\left(
	n^{-1/3}(\log n)^{1/3}
	\right)
	=
	o(1).
	$$
Hence,
	$$
	\int_{x_{n,0}}^{x_{n,N_n}}
	\Ai^2(x)dx
	=
	(1+o(1))
	\int_{a_n}^{b_n}
	\Ai^2(x)dx.
	$$
	
Finally, since $\Ai(x)$ is decreasing,
	$$
	0\le
	\Delta_n\Ai^2(x_{n,N_n})
	\le
	\Delta_n\Ai^2(a_n).
	$$
Combining this with the preceding estimate gives
	$$
	\Delta_n\Ai^2(x_{n,N_n})
	=
	o\left(
	\int_{a_n}^{b_n}\Ai^2(x)\,dx
	\right).
	$$
Restoring the final summand therefore yields
	$$
	\Delta_n
	\sum_{j=0}^{N_n}
	\Ai^2(x_{n,j})
	\sim
	\int_{a_n}^{b_n}
	\Ai^2(x)dx.
	$$
Substituting the definitions of $a_n$ and $b_n$ proves
	\eqref{eq:scaled-Riemann}.
\end{proof}

\begin{proposition}For every fixed $c>0$, the following tail probability estimate holds as $n\to\infty$:
	\begin{equation}\label{概率估计}
	P(A_n(c))\sim\frac{C_+}{8\pi c}n^{-p(c) }(\log n)^{-\frac23} .
	\end{equation}
where $A_n(c):=\{X_n\ge|a|n+cn^{\frac13}(\log n)^{\frac23}\}$ and $p(c):=\frac13+\kappa c^{\frac32}$.
\end{proposition}
\begin{proof}
Fix $0<c<M$. Decompose $P(A_n(c))$ into the following three terms, writing $\sigma_n:=n^{\frac13}(\log n)^{\frac23}$:
	$$S_{1,n}:=\sum_{c\sigma_n\le y-|a|n\le M\sigma_n}p_n(y), \qquad S_{2,n}:=\sum_{M\sigma_n< y-|a|n\le \delta_0n}p_n(y),$$ 
	$$S_{3,n}:=\sum_{ y>(|a|+\delta_0)n}p_n(y). $$
	
For $S_{1,n}$, the proposition~\ref{airy估计} and lemma~\ref{eq:scaled-Riemann} give
$$
	S_{1,n}=\sum_{c\sigma_n\le d\le M\sigma_n}2\alpha^2 C_+n^{-\frac23}\Ai^2(\alpha n^{-\frac13}d)\left ( 1+o(1) \right )\sim\alpha C_+n^{-\frac13}\int_{\alpha c(\log n)^{\frac23}}^{\alpha M(\log n)^{\frac23}}\Ai^2(x)dx.
$$
By \eqref{平方尾估计},
	$$S_{1,n}\sim\frac{ C_+}{8\pi c}n^{-p(c) }(\log n)^{-\frac23}.$$
	
For $S_{2,n}$, the corollary~\ref{大偏差推论} gives
	$$S_{2,n}\le Cn\exp\left \{-(\kappa-\epsilon)M ^{\frac32}\log n  \right \}=Cn^{1-(\kappa-\epsilon)M ^{\frac32}}. $$
Choose $\epsilon<\kappa/2$ and $M ^{\frac32}>2\kappa^{-1}(2+p(c))$ so that
	$$1-(\kappa-\epsilon)M ^{\frac32}<-p(c)-1.$$
Then $S_{2,n}=o(S_{1,n})$.
	
For $S_{3,n}$, corollary~\ref{S3n} gives $S_{3,n}\le Cne^{-cn}=o(S_{1,n})$.
	
Combining the three estimates proves \eqref{概率估计}.
\end{proof}

\begin{theorem}Let $0<|a|<1$. If $C_+>0$, then
\begin{equation}\label{右对数律}
\underset{n\to\infty}{\limsup }\ \frac{X_n-|a|n}{n^{\frac13}(\log n)^{\frac23}} = \left ( \frac{|b|\sqrt{|a|}  } {2\sqrt2}  \right ) ^\frac23 ,\qquad  P-a.s;
\end{equation}
If $C_{-}>0$, then
\begin{equation}\label{左对数律}
	\underset{n\to\infty}{\liminf }\ \frac{X_n+|a|n}{n^{\frac13}(\log n)^{\frac23}} =-\left ( \frac{|b|\sqrt{|a|}  } {2\sqrt2}  \right ) ^\frac23  ,\qquad  P-a.s.
	\end{equation}
\end{theorem}
\begin{proof}Since
$$\sum_{n\ge3}n^{-p}(\log n)^{-\frac23} =\left\{\begin{matrix}
<+\infty, & p>1, \\
=+\infty,& p\le1 .
\end{matrix}\right.$$
the critical value is determined by $p(c)=\frac{1}{3} +\kappa c_*^{\frac32} =1$, which gives
$$c_*=\left ( \frac{|b|\sqrt{|a|}  } {2\sqrt2}  \right ) ^\frac23.$$

If $c>c_*$, then $p(c)>1$ and
$$\sum_{n\ge1}P(A_n(c))<+\infty$$
The Borel--Cantelli lemma implies $P(A_n(c)\ \mathrm{i.o.})=0$. Since this holds for every such $c$, we obtain
$$\underset{n\to\infty}{\limsup }\ \frac{X_n-|a|n}{n^{\frac13}(\log n)^{\frac23}}\le c_* ,\qquad P-\mathrm{a.s.};$$

If $0<c<c_*$, then $p(c)<1$, so
$$\sum_{n\ge1}P(A_n(c))=+\infty$$
Since the measurement outcomes $X_n$ are mutually independent, the events $A_n(c)$ are independent. The Borel--Cantelli lemma therefore gives $P(A_n(c)\ \mathrm{i.o.})=1$, and the same argument yields
$$\underset{n\to\infty}{\limsup }\ \frac{X_n-|a|n}{n^{\frac13}(\log n)^{\frac23}}\ge c_* ,\qquad P-\mathrm{a.s.};$$

Combining the above arguments, we obtain \eqref{右对数律}. The validity of \eqref{左对数律} follows similarly. This completes the proof.
\end{proof}
		
\end{document}